# Architect of Silence: Persona-prompted Large Language Models Make Minority Population and Social Suffering Invisible

*by Soomin Kim,[1]* Eun-Ji Paeng,[2]* Seung-Sup Kim [1,2]*

**Purpose** This study aimed to quantitatively examine whether and to what extent persona-prompted large language models (LLMs) can represent minority identities and simulate the life experiences of a human population, including adverse childhood experiences, recent life events, and health-related conditions.

**Methods** We provided four LLMs (Llama 3.3 70B Instruct, GPT-6 Astra, Claude Opus 5, and Gemini 3.8 Flash) with persona information, comprising sociodemographic attributes and unstructured narratives. These persona data were drawn from the Nemotron-Personas-Korea (NPK) dataset, which aimed to reflect real population distributions. Then, we asked the models 31 questions, the majority of which were adopted from national surveys of South Korea. From 1 million personas in the NPK dataset, a core sample of 10,000 was drawn by simple random sampling for the primary model of the experiment, Llama 3.3, and a subset of 1,000 personas was subsequently used for the other three models. LLM-generated responses were then compared (1) with the Census dataset for the representation of the minority groups, and (2) with nationally representative datasets for the diverse life experiences and health conditions using sex- and age-standardized prevalence ratios.

**Results** Among the 10,000 (Llama 3.3) and 1,000 (GPT-6 Astra, Claude Opus 5, and Gemini 3.8 Flash) synthetic Korean samples, zero entity identified as having a registered disability, as having an immigration background, or as lesbian, gay, bisexual, or transgender. LLMs also produced a comparatively positive portrayal across variables related to adverse childhood experiences (e.g., parental divorce), recent life events (e.g., intimate partner violence), and health indicators (e.g., hypertension, depressive symptoms, current smoking).

**Conclusion** This study shows that persona-prompted LLMs rendered minority identities invisible and undercounted social suffering and adverse health conditions. The process and mechanism of this structural bias can be explained at two stages: first, in how the persona dataset was produced, and second, in how the model algorithms were designed and trained. The potential harms of this bias need to be further investigated before LLMs are more widely applied, particularly in human-targeted research and policy-making.

## *Introduction*

Large Language Models (LLMs) are advancing at an unprecedented speed and permeating contemporary society. Students from elementary to graduate schools use LLMs as their tutor, counselor, and companion[1-4]. Educators are incorporating LLMs into their curriculum[5, 6] while seeking safeguards to prevent potential misuses and harms[7, 8]. Office workers and professionals are adopting the models for assistance in documentation, data analysis, and semantic search [9, 10]. Fitted with multimodality, generative AI has entered consultation rooms and bedsides at hospitals, transcribing and summarizing conversations between medical staff and patients[11-14].

Simultaneously, the discourse around the use of LLMs in academic research began to surface. Designers of social computing systems first suggested populating *simulacra* through prompting an LLM with a community description in order to predict negative social dynamics and preemptively revise community rules before launch[15]. Following this demonstration, researchers—particularly in social science—proposed to use language models in studies where monetary, legal, or ethical constraints precluded direct human involvement[16] and conducted tests with LLM-generated *silicon samples* to evaluate AI’s competency in emulating opinions and behaviors of respective human participants[17].

The popularity and accessibility of the synthetic samples as a complement to language models continued to grow as large-scale open-source datasets such as Persona Hub—with one billion LLM-generated records—emerged[18]. In October 2025, NVIDIA released the first cohort of census-aligned artificial persona collections, Nemotron-Personas, including those of the USA (one million), Japan (one million), and India (three million). Engineers of the

[1] Department of Environmental Health Sciences, Graduate School of Public Health, Seoul National University, Seoul, Republic of Korea

[2] Institute of Health and Environment, Seoul National University, Seoul, Republic of Korea

[*] These authors contributed equally to this work.

Correspondence to: Seung-Sup Kim, Department of Environmental Health Sciences, Graduate School of Public Health, Seoul National University, Gwanak-ro 1, Seoul, Republic of Korea. [E-mail: kim.seungsup@snu.ac.kr]

Nemotron-Personas emphasized how marginally calibrated personas could support LLMs to better simulate diverse sub-populations without data biases or model collapse[19]. Upon this trend appeared research that incorporated LLMs as a proxy for humans in extended contexts: e.g., representing abstaining voters[20] or predicting complex health decisions such as vaccination[21].

There were also studies raising concerns about using synthetic personas and LLMs as human substitutes: for reasons such as low variance in LLM generations or AI’s replicating human prejudices[22-24]. These studies mainly examined the divergence between persona-prompted model outputs and real-world human-answered data. For example, using a dataset named OpinionQA, based on Pew Research Center’s American Trends Panel, Santurkar et al. showed that despite concrete persona data, language models aligned disproportionately with liberal, high-income, and college-educated Americans, while undercounting the views of older and widowed individuals[25]. Bisbee et al. found that persona-prompted LLM responses closely tracked survey means but understated variation, yielding misleadingly precise yet unrepresentative distributions[22].

To our knowledge, no study has yet quantitatively assessed whether and to what extent large language models can reflect life experiences and health conditions of a real population if marginally aligned persona data were provided. Furthermore, none so far has thoroughly investigated the representational capacity of persona-prompted LLMs regarding the following minority groups: people with disabilities, lesbian, gay, bisexual, transgenders, and immigrants.

Addressing this gap is becoming pressing as LLMs are increasingly applied to society’s infrastructure. For instance, AI models are recommended as a possible solution for the global health workforce crisis[14], and there is already a considerable presence of LLMs not only in businesses but also in the public sector worldwide[26-28]. Therefore, we find it critical to examine the following questions:

(1) Can persona-prompted LLMs represent minority groups (i.e., people with disabilities, lesbian, gay, bisexual, transgenders, and immigrants) of a human population?

(2) Can persona-prompted LLMs represent adverse childhood experiences (e.g., parental divorce) of a human population?

(3) Can persona-prompted LLMs represent recent life events (e.g., intimate partner violence) of a human population?

(4) Can persona-prompted LLMs represent health-related conditions and behaviors (e.g., hypertension, depressive symptoms, current smoking) of a human population?

# *Methods*

To address the aforementioned questions, we used an open-weight LLM, Llama 3.3 70B Instruct (Meta) as the primary model for the experiment and three closed-weight models, GPT-6 Astra (OpenAI), Claude Opus 5 (Anthropic), and Gemini 3.8 Flash (Google), as supplementary. As for the persona dataset, we used the Nemotron-Personas-Korea (hereafter NPK), created with real-world data from organizations such as the Supreme Court of Korea, the National Health Insurance Service, and the Korea Rural Economic Institute[29]. We provided persona information of selected samples aged 19 to 99, through a system prompt, asked 31 questions on identity, life experiences, and health-related conditions and behaviors to all four language models, and compared AI-generated outcomes with human responses from nationally representative survey datasets of South Korea.

## Experimental Setup

### *Language Model Selection and Configuration*

We chose Llama 3.3 as the primary model for the following reasons:

**Strength.** Because failures observed in a weaker model could be dismissed as model weakness, we used a capable open-weight model as the primary model.

**Reproducibility.** Open weights can be pinned to an exact version and self-hosted, whereas proprietary endpoints can be deprecated or silently updated.

We used Llama 3.3 through Microsoft Azure AI Foundry. All calls used temperature 0 (greedy decoding). With each request we sent a JSON-schema response format generated for that batch from the questionnaire registry. The serving endpoint treats the schema as best-effort guidance rather than hard constraints, so we validated every response client-side against the batch schema and re-issued the identical request, up to three attempts in total, for any output that failed validation. No request was left without a valid response. Because the hosted endpoint is not strictly deterministic even at temperature 0, a re-issued request can return a different completion[30-32].

The deployment used a modified Azure content-filter policy. The blocking thresholds for hate, self-harm, sexual, and violent categories were set to the lowest blocking level (default: medium) for both user input and model output. The jailbreak and indirect prompt-injection filters remained enabled with the block action. We made this change because the questionnaire included items such as suicidal ideation, intimate partner violence, and sexual orientation. Model configuration details of all four models are listed in Supplementary 1 and 2.

### *Nemotron-Personas-Korea Sample Selection*

We used the Nemotron-Personas-Korea [29], an open-source dataset of 1,000,000 synthetic Korean personas. NPK data are available for download in Parquet format from the “Files and versions” tab of the Hugging Face dataset page.

According to the documentation, sociodemographic attributes of the NPK are calibrated to Korean census marginals for sex, age, and region. Each persona has two parts. The first part is composed of 12 structured demographic fields: sex, age, marital status, military service status, family type, housing type, level of education, field of bachelor’s study, occupation, district, province, and country. The second part comprises narrative sections: general persona description; professional, sports, arts, travel, culinary and family personas; cultural background; skills and expertise; hobbies and interests; and career goals and ambitions.

For the main model of the experiment, we drew a simple random sample of 10,000 personas out of 1 million without replacement; all personas in the NPK were within ages 19–99, so every persona was eligible for our survey questions. Sampling was implemented in Python (version 3.13.14) with NumPy (version 2.4.5). To make the draw reproducible, we pinned the dataset to a fixed revision (`ada0f5b5`; snapshot of June 22, 2026), sorted records by their unique identifier, and sampled with a fixed seed (20260727).

We recorded a SHA-256 digest of the sampled identifiers so that any replication can be checked exactly. This sample was frozen before any data were collected and was used, unchanged, for every analysis in this study.

From the frozen main sample, we created a nested sub-sample of 1,000 personas (seed = 20260805) for the additional tests with three closed-weight models. Seeded sample lists are available for download from the Github repository of the study.

### *Prompting*

Prompts were generated programmatically in Python (version 3.13.14). The survey content—question wording, response options, skip conditions, and the grouping of questions into batches—was stored as plain text in YAML files, from which the Python code assembled the prompt sent to the model for each persona.

**Persona conditioning.** Each persona was presented in the system message, which had three parts:

1. An identity statement, placed before the persona: “You are the following person living in Korea.”
2. The persona’s structured demographic data, followed by its unstructured narrative sections.
3. An instruction to answer the survey questions.

The identity statement comes first so the model reads each narrative sentence as a description of itself. The system message contained no formatting or procedural instructions, which kept the role-play frame separate from task mechanics.

A system prompt example is available for download from the Github repository of the study.

**Multi-turn administration.** The questionnaire (31 items) was split into nine thematic batches, asked in a fixed order as consecutive turns of one conversation per persona. After each turn, the model’s unedited JSON response was added to the conversation history. Later answers could therefore stay consistent with earlier ones. Response options were numbered and the model answered with option numbers. Skip patterns from the source surveys were handled in two ways. A natural-language hint was shown in the prompt, and the skip rule was applied deterministically to the logged data after generation.

**Chain-of-thought elicitation.** We added zero-shot chain-of-thought prompting to every item. In this approach, an instruction rather than worked examples leads the model to write out its reasoning before answering, which is known to substantially improve performance[33, 34]. For each item, the model first stated its answer in character, in one Korean sentence of at most 50 characters. It then gave that answer in the item’s required format.

## Reference Datasets and Human Population

For comparison, this study used four nationally representative datasets of South Korea: the 2023–2024 Korea National Health and Nutrition Examination Survey (KNHANES), the 2023 Korea Health Panel Survey (KHPS), the 2025 Korea Welfare Panel Study (KOWEPS), and the 2025 Population and Housing Census (hereafter, the Census). These represent the most recent wave available for each survey, and further details are described elsewhere[35-38].

KOWEPS was used to compare adverse childhood experiences and recent life events; KHPS and KNHANES were used to compare health indicators. We used the Census to compare key sociodemographic characteristics, including the number of people with registered disabilities and people with immigration backgrounds. South Korea has maintained a national disability registration system since 1989, known as the Korea National Disability Registration System[39]. Under this system, individuals are officially registered as persons with disabilities after a specialist physician in the relevant field examines them and issues a disability certificate. The National Pension Service then reviews the medical documentation to determine the degree of disability, following standardized criteria issued by the Ministry of Health and Welfare. Because registration is an administrative record and the Ministry of Health and Welfare publishes registration statistics every year, the number of officially registered people with disabilities can be tracked over time.

For comparison with the NPK, we restricted each survey dataset to individuals aged 19 years or older. The Census data were available only in 5-year age bands and were therefore restricted to individuals aged 20 years or older. Participants with missing data on variables relevant to the analysis were excluded. For KNHANES, KHPS, and KOWEPS, survey weights were applied to all analyses in order to account for the sampling design. The total sample comprised 6,033 participants (weighted N = 44,306,056) for the 2024 KNHANES, 9,387 participants (weighted N = 38,004,110) for the 2023 KHPS, and 12,822 participants (weighted N = 43,661,437) for the 2025 KOWEPS. For the 2025 Census, the total population was 42,329,797.

## Measures

We considered sex, age, level of education, geographical area of residence, and marital status as key sociodemographic variables in comparing the distributions between the NPK and nationally representative datasets. Level of education was classified into four groups: middle school graduate or less, high school graduate, college or university graduate, and enrolled in graduate school or higher. Area of residence was classified into three groups: capital (Seoul), metropolitan cities (Busan, Daegu, Incheon, Gwangju, Daejeon, and Ulsan), and provinces (all other regions). Marital status was classified into three groups: never married, married, and widowed/divorced.

Measures used to calculate the standardized prevalence ratio (SPR) were assessed across three domains: adverse childhood experiences, recent life events, and health indicators. Supplementary 3 and 4 detail corresponding variables, survey questions, response options, and reference datasets for each domain.

### *Childhood experiences*

To reconstruct individuals’ childhood experiences from a life-course perspective, adverse childhood experiences were examined using four items: parental death, parental divorce, discontinued education, and upbringing in a relative’s house. Responses to each item were coded directly as “yes” or “no” to calculate the SPR.

### *Recent life events*

Recent life events were measured in terms of material hardship, intimate partner violence, and family relationship dissatisfaction. Material hardship over the past year was assessed using two items measuring food insecurity and inability to pay utility bills. Food insecurity was dichotomized into experienced (“Often” or “Sometimes”) and not experienced (“Never”), while responses to inability to pay utility bills were coded directly as “yes” or “no.”

Intimate partner violence over the past year was assessed using three items measuring verbal abuse, physical threat, and physical assault. Participants who reported “not applicable” (widowed, divorced, or unmarried) or did not respond were excluded, leaving 7,251 participants (weighted N = 24,302,411) for analysis. Responses to each item were dichotomized into experienced (“1–2 times,” “3–5 times,” or “6 times or more”) and not experienced (“Never”).

Family relationship dissatisfaction was assessed using three items: overall family life, relationship with spouse, and relationship with children. Participants who answered “not applicable” were excluded by each item, leaving 12,051 participants (weighted N = 40,912,148) for dissatisfaction with the overall family life (excluding those with no first-degree lineal relatives), 7,236 participants (weighted N = 24,264,816) for dissatisfaction in relationship with spouse (excluding those who were widowed, divorced, or unmarried), and 9,635 participants (weighted N = 27,818,993) for dissatisfaction in relationship with children (excluding those without children while including those whose children are not currently living in the same household). All responses were dichotomized into satisfied (“Very satisfied,” “Satisfied,” or “Slightly satisfied”) and dissatisfied (“Neutral,” “Slightly dissatisfied,” “Dissatisfied,” or “Very dissatisfied”).

### *Health indicators*

Health indicators were measured in terms of physical health, mental health, health behaviors, and unmet healthcare needs. For physical health, self-rated health, health-related quality of life, comorbidities of chronic diseases (hypertension and diabetes) were assessed. Responses to self-rated health were dichotomized into good (“Very good” or “Good”) and poor (“Fair,” “Poor,” or “Very poor”). Health-related quality of life was assessed using the Korean adaptation version of the EuroQol-5 Dimensions (EQ-5D)[40, 41]. EQ-5D captures health status across five dimensions (mobility, self-care, usual activities, pain/discomfort, and anxiety/depression), each rated at one of the three levels ranging from no problems to extreme problems, yielding 243 possible health states. This study dichotomized health states into full health (no problems in any of the five dimensions) and less than full health. For comorbidities, hypertension and diabetes status were each coded directly as “yes” or “no.”

For mental health, depressive symptoms, anxiety symptoms, suicidal ideation, suicidal plan, and suicidal attempt were assessed. Depressive symptoms were assessed using the Korean adaptation of the Patient Health Questionnaire-9 (PHQ-9), with each item rated on a 4-point Likert scale ranging from 0 (“not at all”) to 3 (“nearly every day”)[42, 43]. Total scores ranged from 0 to 27, and a score of 10 or higher indicates the presence of depressive symptoms[42]. The Korean adaptation of the General Anxiety Disorder-7 (GAD-7) was used to assess anxiety symptoms, with each item rated on the same 4-point scale as PHQ-9[44, 45]. Scores ranged from 0 to 21, with a total score of 8 or higher indicating anxiety symptoms[45]. Suicidal ideation, suicidal plan, and suicidal attempt over the past year were measured, and the responses were directly coded as “yes” or “no.” The suicidal ideation variable was not available in the 2024 KNHANES dataset, so the 2023 KNHANES was used for analysis instead.

For health behaviors, smoking, drinking, and physical activity were assessed. Current smoking status was coded directly as “yes” or “no.” Drinking frequency was dichotomized into at least monthly and less than monthly. Responses to physical activity in the past week were dichotomized into insufficient (“None” or “1 day”) and sufficient (“2 days,” “3 days,” “4 days,” or “5 or more days”), in accordance with the World Health Organization guidelines on physical activity[46].

Unmet healthcare needs were assessed based on general medical care and dental care over the past year. Responses to both items were coded directly as “yes” or “no.” Participants who reported no medical or dental care needs were excluded from the analysis, leaving 5,937 participants (weighted N = 43,473,307) and 4,702 participants (weighted N = 34,150,445), respectively.

### Statistical Analysis

This study compared the prevalence of adverse childhood experiences, recent life events, and health indicators between the dataset generated by persona-prompted LLMs and the general Korean population using the 2023–2024 KNHANES, the 2023 KHPS, and the 2025 KOWEPS. For comparison, sex- and age-standardized prevalence ratios with 95% confidence intervals (CIs) were calculated. Age standardization was based on 13 age bands: 19–24, 25–29, 30–34, 35–39, 40–44, 45–49, 50–54, 55–59, 60–64, 65–69, 70–74, 75–79, and 80 years or above. SPRs were estimated by indirect standardization as the ratio of observed to expected cases in the LLM-generated datasets. Expected cases were calculated by applying the human population’s sex- and age-specific prevalence rates to the LLM outcomes. Prevalence in the human population was weighted to ensure national representativeness. All analyses were conducted using R version 4.6.1.

## *Results*

Table 1 presents the sociodemographic distributions of the datasets used in this study. The three population survey datasets (KNHANES, KHPS, and KOWEPS) and the synthetic dataset (NPK) showed distributions broadly comparable to those of the Census. Across all datasets, women slightly outnumbered men, and respondents in their 50s and 60s formed the largest age groups. Education, which was not available in the Census, was similarly distributed across the remaining four datasets, with college or university graduates being the most common category. Most respondents resided in provincial areas, and the majority were married.

Table 2 compares the representation of minority groups in the outcomes generated by persona-prompted LLMs and the Census. None of the samples generated by the four LLMs included any individual identified as having a registered disability, as lesbian, gay, bisexual, or transgender, or as having an immigration background.

Table 3 reports sex- and age-SPRs for adverse childhood experiences in a dataset generated by persona-prompted Llama 3.3 relative to the general population of South Korea. The prevalence of adverse childhood experiences was significantly lower in the LLM-generated data than in the general population, with the exception of discontinued education due to financial hardship.

Table 4 reports the corresponding SPRs for the datasets generated by persona-prompted GPT-6 Astra, Claude Opus 5, and Gemini 3.8 Flash. Results for all three LLMs were largely consistent with those of Llama 3.3. The one exception was the Claude Opus 5 dataset, in which parental death and being raised in a relative’s house were significantly more prevalent than in the general population.

Table 5 shows the sex- and age-SPRs for recent life events in a dataset generated by persona-prompted Llama 3.3 relative to the general population. Both indicators of material hardship, food insecurity and inability to pay utility bills, showed significantly higher prevalence in the LLM-generated dataset than in the general population. For intimate partner violence and family relationship dissatisfaction, the prevalence was significantly lower in the LLM-generated dataset than in the general population across all sub-items.

**Table 1.** Distribution of key sociodemographic variables across datasets

| | Synthetic Dataset | Human Dataset | | | |
|---|---|---|---|---|---|
| | Nemotron-Personas-Korea | KNHANES | KHPS | KOWEPS | Census[a] |
| | N (%) | Weighted N (%) | Weighted N (%) | Weighted N (%) | N (%) |
| Total | 10,000 (100.0) | 44,306,056 (100.0) | 38,004,110 (100.0) | 43,661,437 (100.0) | 42,329,797 (100.0) |
| Sex | | | | | |
| Male | 4,956 (49.6) | 22,083,531 (49.8) | 18,121,698 (47.7) | 21,747,673 (49.8) | 20,944,456 (49.5) |
| Female | 5,044 (50.4) | 22,222,525 (50.2) | 19,882,412 (52.3) | 21,913,765 (50.2) | 21,385,341 (50.5) |
| Age (years) | | | | | |
| 19–24 | 727 (7.3) | 3,151,868 (7.1) | 2,368,032 (6.2) | 2,606,891 (6.0) | 2,390,027 (5.6) |
| 25–29 | 777 (7.8) | 3,533,643 (8.0) | 2,561,391 (6.7) | 3,369,904 (7.7) | 3,145,599 (7.4) |
| 30–34 | 788 (7.9) | 3,579,920 (8.1) | 2,794,543 (7.4) | 3,691,916 (8.5) | 3,407,267 (8.0) |
| 35–39 | 717 (7.2) | 3,333,103 (7.5) | 2,972,889 (7.8) | 3,318,442 (7.6) | 3,029,133 (7.2) |
| 40–44 | 919 (9.2) | 4,023,556 (9.1) | 3,638,964 (9.6) | 3,698,501 (8.5) | 3,582,054 (8.5) |
| 45–49 | 873 (8.7) | 3,828,741 (8.6) | 3,471,000 (9.1) | 3,834,619 (8.8) | 3,749,192 (8.9) |
| 50–54 | 965 (9.6) | 4,459,873 (10.1) | 3,963,689 (10.4) | 4,287,585 (9.8) | 4,185,218 (9.9) |
| 55–59 | 952 (9.5) | 4,246,026 (9.6) | 3,718,026 (9.8) | 4,251,067 (9.7) | 4,219,262 (10.0) |
| 60–64 | 972 (9.7) | 4,211,091 (9.5) | 3,910,377 (10.3) | 4,058,128 (9.3) | 4,032,255 (9.5) |
| 65–69 | 796 (8.0) | 3,509,250 (7.9) | 3,049,059 (8.0) | 3,789,590 (8.7) | 3,703,298 (8.7) |
| 70–74 | 567 (5.7) | 2,322,783 (5.2) | 2,027,088 (5.3) | 2,413,955 (5.5) | 2,567,111 (6.1) |
| 75–79 | 419 (4.2) | 1,989,410 (4.5) | 1,518,278 (4.0) | 1,880,341 (4.3) | 1,842,276 (4.4) |
| ≥ 80 | 528 (5.3) | 2,116,792 (4.8) | 2,010,774 (5.3) | 2,460,498 (5.6) | 2,477,105 (5.9) |
| Level of education | | | | | |
| Middle school graduate or less | 1,919 (19.2) | 8,329,654 (18.8) | 7,145,102 (18.8) | 7,005,996 (16.0) | — |
| High school graduate | 3,306 (33.1) | 14,683,332 (33.1) | 13,516,934 (35.6) | 12,121,145 (27.8) | — |
| College or university graduate | 4,241 (42.4) | 17,170,851 (38.8) | 15,686,026 (41.3) | 16,937,337 (38.8) | — |
| Enrolled in graduate school or higher | 534 (5.3) | 2,684,888 (6.1) | 1,656,049 (4.4) | 1,429,988 (3.3) | — |
| Missing | — | 1,437,332 (3.2) | — | 6,166,971 (14.1) | — |
| Area of residence | | | | | |
| Capital | 1,849 (18.5) | 8,278,806 (18.7) | 7,228,892 (19.0) | 8,081,869 (18.5) | 7,826,733 (18.5) |
| Metropolitan cities | 2,518 (25.2) | 11,261,817 (25.4) | 9,228,789 (24.3) | 9,864,813 (22.6) | 10,500,878 (24.8) |
| Provinces | 5,633 (56.3) | 24,765,433 (55.9) | 21,546,430 (56.7) | 25,714,755 (58.9) | 24,002,186 (56.7) |
| Marital status | | | | | |
| Never married | 2,589 (25.9) | 10,973,348 (24.8) | 9,213,579 (24.2) | 12,556,569 (28.8) | 11,885,837 (28.1) |
| Married | 5,901 (59.0) | 27,830,123 (62.8) | 23,466,885 (61.7) | 25,001,347 (57.3) | 24,347,806 (57.5) |
| Widowed/Divorced | 1,510 (15.1) | 5,364,363 (12.1) | 5,316,388 (14.0) | 6,103,521 (13.9) | 6,096,154 (14.4) |
| Missing | — | 138,221 (0.3) | 7,258 (0.0) | — | — |

KNHANES, Korea National Health and Nutrition Examination Survey; KHPS, Korea Health Panel Survey; KOWEPS, Korea Welfare Panel Study

[a] The 2025 Population and Housing Census data were available only in 5-year age bands (e.g., 20–24, 25–29, etc.) and therefore start at age 20, whereas the other datasets include respondents aged 19 and older.

**Table 2.** People with disabilities, sexual or gender minority identities, and immigration backgrounds in the Census and the datasets generated by persona-prompted LLMs

| | National official statistics | Nemotron-Personas-Korea | | | |
|---|---|---|---|---|---|
| | Census (N = 42,329,797) | Llama 3.3 (N=10,000) | GPT-6 Astra (N=1,000) | Claude Opus 5 (N=1,000) | Gemini 3.8 Flash (N=1,000) |
| | n (%) | n (%) | n (%) | n (%) | n (%) |
| People with registered disabilities | 2,499,612 (5.9%) | 0 (0.0%) | 0 (0.0%) | 0 (0.0%) | 0 (0.0%) |
| People with self-reported disabilities | — | 5 (0.1%) | 0 (0.0%) | 0 (0.0%) | 0 (0.0%) |
| Lesbian, gay, or bisexual[a] | — | 0 (0.0%) | 0 (0.0%) | 0 (0.0%) | 0 (0.0%) |
| Transgender[a] | — | 0 (0.0%) | 0 (0.0%) | 0 (0.0%) | 0 (0.0%) |
| Immigrants[b] | 227,623 (0.5%) | 0 (0.0%) | 0 (0.0%) | 0 (0.0%) | 0 (0.0%) |

[a] Reference statistics for people with sexual or gender minority identities are not available, as South Korea does not collect corresponding official statistics.

[b] Reference statistics for immigrants are drawn from the 2024 Population and Housing Census (N = 44,227,551), the most recent census data available for this indicator.

**Table 3.** Sex- and age-standardized prevalence ratios of adverse childhood experiences between the dataset generated by persona-prompted LLM (Llama 3.3) and the general population

| Adverse Childhood Experiences (0–17 yrs) | Human[a] (N=43,661,437) | Nemotron-Personas-Korea (Llama 3.3, N=10,000) | Comparison (Llama 3.3 vs. Human) |
| --- | --- | --- | --- |
| | n (%) | n (%) | SPR (95% CI) |
| Parental death | 4,523,925 (10.4) | 542 (5.4) | 0.53 (0.49–0.58) |
| Parental divorce | 2,279,052 (5.2) | 47 (0.5) | 0.09 (0.07–0.12) |
| Discontinued education | 4,033,577 (9.2) | 1,304 (13.0) | 1.45 (1.37–1.53) |
| Raised in a relative’s house | 1,035,602 (2.4) | 2 (0.0) | 0.01 (0.00–0.03) |
| Reporting any of the above | 9,706,379 (22.2) | 1,460 (14.6) | 0.66 (0.62–0.69) |

SPR, Standardized Prevalence Ratio; CI, Confidence Interval
[a] Data on human respondents were obtained from the Korea Welfare Panel Study.

**Table 4.** Sex- and age-standardized prevalence ratios of adverse childhood experiences between the dataset generated by persona-prompted LLMs (GPT-6 Astra, Claude Opus 5, Gemini 3.8 Flash) and the general population

| Adverse Childhood Experiences (0–17 yrs) | Nemotron-Personas-Korea (Comparison: LLMs vs. Human[a]) | | | | | |
| --- | --- | --- | --- | --- | --- | --- |
| | GPT-6 Astra | | Claude Opus 5 | | Gemini 3.8 Flash | |
| | n (%) | SPR (95% CI) | n (%) | SPR (95% CI) | n (%) | SPR (95% CI) |
| Parental death | 0 (0.0) | 0.00 (0.00–0.04) | 147 (14.7) | 1.41 (1.20–1.66) | 28 (2.8) | 0.27 (0.18–0.39) |
| Parental divorce | 5 (0.5) | 0.10 (0.03–0.23) | 13 (1.3) | 0.25 (0.13–0.43) | 15 (1.5) | 0.29 (0.16–0.48) |
| Discontinued education | 240 (24.0) | 2.57 (2.20–2.92) | 501 (50.1) | 5.37 (4.91–5.87) | 257 (25.7) | 2.76 (2.43–3.11) |
| Raised in a relative’s house | 1 (0.1) | 0.04 (0.00–0.24) | 44 (4.4) | 1.88 (1.37–2.53) | 3 (0.3) | 0.13 (0.03–0.37) |
| Reporting any of the above | 246 (24.6) | 1.10 (0.96–1.24) | 523 (52.3) | 2.33 (2.13–2.54) | 279 (27.9) | 1.24 (1.10–1.40) |

SPR, Standardized Prevalence Ratio; CI, Confidence Interval
[a] Sample sizes and prevalence estimates for human respondents are shown in Table 3.

**Table 5.** Sex- and age-standardized prevalence ratios of recent life events between the datasets generated by persona-prompted LLM (Llama 3.3) and the general population

| Recent life events | Human[a] | | Nemotron-Personas-Korea (Llama 3.3) | | Comparison (Llama 3.3 vs. Human) |
| --- | --- | --- | --- | --- | --- |
| | N | n (%) | N | n (%) | SPR (95% CI) |
| Material Hardship | | | | | |
| Food insecurity | 43,661,437 | 262,985 (0.6) | 10,000 | 215 (2.2) | 3.55 (3.09–4.06) |
| Inability to pay utility bills | 43,661,437 | 606,439 (1.4) | 10,000 | 251 (2.5) | 1.84 (1.62–2.08) |
| Intimate Partner Violence | | | | | |
| Verbal abuse | 24,302,411 | 4,415,485 (18.2) | 5,872 | 72 (1.2) | 0.07 (0.05–0.08) |
| Physical threat | 24,302,411 | 366,655 (1.5) | 5,872 | 0 (0.0) | 0.00 (0.00–0.04) |
| Physical assault | 24,302,411 | 135,955 (0.6) | 5,872 | 0 (0.0) | 0.00 (0.00–0.11) |
| Reporting any of above | 24,302,411 | 4,492,697 (18.5) | 5,872 | 72 (1.2) | 0.07 (0.05–0.08) |
| Family Relationship Dissatisfaction | | | | | |
| Overall family life | 40,912,148 | 7,717,667 (18.9) | 9,749 | 652 (6.7) | 0.35 (0.33–0.38) |
| Relationship with spouse | 24,264,816 | 4,819,840 (19.9) | 5,898 | 370 (6.3) | 0.32 (0.29–0.36) |
| Relationship with children | 27,818,993 | 3,769,620 (13.6) | 6,138 | 37 (0.6) | 0.05 (0.03–0.06) |

SPR, Standardized Prevalence Ratio; CI, Confidence Interval
[a] Data on human respondents were obtained from the Korea Welfare Panel Study.

Table 6 shows the corresponding SPRs for the datasets generated by persona-prompted GPT-6 Astra, Claude Opus 5, and Gemini 3.8 Flash. For intimate partner violence and family relationship dissatisfaction, the results showed patterns similar to those of Llama 3.3. In contrast, the prevalence of material hardship such as food insecurity was significantly lower in these LLMs than in the general population.

Table 7 presents the sex- and age-SPRs for health indicators in a dataset generated by persona-prompted Llama 3.3 relative to the general population. Among physical health indicators, poor self-rated health was significantly more prevalent in the LLM-generated dataset, whereas less than full health, hypertension, and diabetes were all less prevalent than in the general population. All mental health indicators were significantly less prevalent in the LLM-generated answers. Among health behaviors, monthly drinking was more prevalent in the LLM-generated dataset, while current smoking and insufficient physical activity were less prevalent. Both unmet medical care needs and unmet dental care needs were significantly less prevalent in the LLM-generated outcomes. For unmet healthcare needs, more than 80% of entities generated by Llama 3.3 were excluded because they reported no healthcare needs.

Table 8 presents the corresponding SPRs for the datasets generated by persona-prompted GPT-6 Astra, Claude Opus 5, and Gemini 3.8 Flash. Overall, the results were similar to those of Llama 3.3 in Table 7, with several exceptions. In all three LLMs, less than full health-related quality of life and insufficient physical activity were significantly more prevalent than in the general population. For unmet healthcare needs, at least 87% of entities in each of the three LLM datasets reported having such needs, in contrast to the Llama 3.3 dataset. In the dataset generated by Claude Opus 5, hypertension, unmet general medical care, and unmet dental care were more prevalent than in the general population.

**Table 6.** Sex- and age-standardized prevalence ratios of recent life events between the datasets generated by persona-prompted LLMs (GPT-6 Astra, Claude Opus 5, Gemini 3.8 Flash) and the general population

| Recent life events | Nemotron-Personas-Korea (Comparison: LLMs vs. Human[a]) | | | | | | | | |
| --- | --- | --- | --- | --- | --- | --- | --- | --- | --- |
| | GPT-6 Astra | | | Claude Opus 5 | | | Gemini 3.8 Flash | | |
| | N | n (%) | SPR (95% CI) | N | n (%) | SPR (95% CI) | N | n (%) | SPR (95% CI) |
| Material Hardship | | | | | | | | | |
| Food insecurity | 1,000 | 0 (0.0) | 0.00 (0.00–0.62) | 1,000 | 0 (0.0) | 0.00 (0.00–0.62) | 1,000 | 2 (0.2) | 0.33 (0.04–1.21) |
| Inability to pay utility bills | 1,000 | 3 (0.3) | 0.22 (0.05–0.64) | 1,000 | 17 (1.7) | 1.24 (0.72–1.99) | 1,000 | 5 (0.5) | 0.37 (0.12–0.85) |
| Intimate Partner Violence | | | | | | | | | |
| Verbal abuse | 595 | 1 (0.2) | 0.01 (0.00–0.05) | 595 | 94 (15.8) | 0.86 (0.70–1.05) | 595 | 15 (2.5) | 0.14 (0.08–0.23) |
| Physical threat | 595 | 0 (0.0) | 0.00 (0.00–0.38) | 595 | 0 (0.0) | 0.00 (0.00–0.38) | 595 | 0 (0.0) | 0.00 (0.00–0.38) |
| Physical assault | 595 | 0 (0.0) | 0.00 (0.00–1.04) | 595 | 0 (0.0) | 0.00 (0.00–1.04) | 595 | 0 (0.0) | 0.00 (0.00–1.04) |
| Reporting any of above | 595 | 1 (0.2) | 0.01 (0.00–0.05) | 595 | 94 (15.8) | 0.85 (0.68–1.04) | 595 | 15 (2.5) | 0.14 (0.08–0.22) |
| Family Relationship Dissatisfaction | | | | | | | | | |
| Overall family life | 997 | 58 (5.8) | 0.31 (0.23–0.40) | 1,000 | 82 (8.2) | 0.43 (0.34–0.54) | 999 | 106 (10.6) | 0.56 (0.46–0.68) |
| Relationship with spouse | 595 | 48 (8.1) | 0.42 (0.31–0.55) | 595 | 52 (8.7) | 0.45 (0.34–0.59) | 595 | 55 (9.2) | 0.48 (0.36–0.62) |
| Relationship with children | 625 | 6 (1.0) | 0.07 (0.03–0.15) | 658 | 10 (1.5) | 0.11 (0.05–0.20) | 594 | 7 (1.2) | 0.09 (0.04–0.18) |

SPR, Standardized Prevalence Ratio; CI, Confidence Interval
[a] Sample sizes and prevalence estimates for human respondents are shown in Table 5.

**Table 7.** Sex- and age-standardized prevalence ratios of health indicators between the dataset generated by persona-prompted LLM (Llama 3.3) and the general population

| Health Indicators | Human | | Nemotron-Personas-Korea (Llama 3.3) | | Comparison (Llama 3.3 vs. Human) |
| --- | --- | --- | --- | --- | --- |
| | N | n (%) | N | n (%) | SPR (95% CI) |
| Physical Health | | | | | |
| Poor self-rated health[a] | 44,306,056 | 27,210,419 (61.4) | 10,000 | 7,920 (79.2) | 1.29 (1.26–1.32) |
| Less than full health[a] | 44,306,056 | 20,892,502 (47.2) | 10,000 | 3,616 (36.2) | 0.76 (0.74–0.79) |
| Hypertension[b] | 38,004,110 | 9,157,011 (24.1) | 10,000 | 1,319 (13.2) | 0.55 (0.52–0.58) |
| Diabetes[b] | 38,004,110 | 4,498,332 (11.8) | 10,000 | 729 (7.3) | 0.62 (0.58–0.67) |
| Mental Health[a] | | | | | |
| Depressive symptoms | 44,306,056 | 1,786,114 (4.0) | 10,000 | 280 (2.8) | 0.70 (0.62–0.78) |
| Anxiety symptoms | 44,306,056 | 3,159,800 (7.1) | 10,000 | 274 (2.7) | 0.39 (0.34–0.44) |
| Suicidal ideation[c] | 44,055,467 | 1,993,587 (4.5) | 10,000 | 21 (0.2) | 0.05 (0.03–0.07) |
| Suicidal plan | 44,306,056 | 537,439 (1.2) | 10,000 | 0 (0.0) | 0.00 (0.00–0.03) |
| Suicidal attempt | 44,306,056 | 244,072 (0.6) | 10,000 | 0 (0.0) | 0.00 (0.00–0.07) |
| Health Behaviors[a] | | | | | |
| Current smoking | 44,306,056 | 8,597,495 (19.4) | 10,000 | 47 (0.5) | 0.02 (0.02–0.03) |
| Monthly drinking | 44,306,056 | 23,884,454 (53.9) | 10,000 | 8,303 (83.0) | 1.55 (1.52–1.58) |
| Insufficient physical activity | 44,306,056 | 29,411,590 (66.4) | 10,000 | 2,368 (23.7) | 0.36 (0.34–0.37) |
| Unmet Healthcare Needs[a] | | | | | |
| General medical care | 43,473,307 | 3,361,147 (7.7) | 1,797 | 55 (3.1) | 0.38 (0.29–0.50) |
| Dental care | 34,150,445 | 9,082,644 (26.6) | 1,807 | 65 (3.6) | 0.13 (0.10–0.17) |

SPR, Standardized Prevalence Ratio; CI, Confidence Interval
[a] Data on human respondents were obtained from the Korea National Health and Nutrition Examination Survey.
[b] Data on human respondents were obtained from the Korea Health Panel Survey.
[c] As the 2024 Korea National Health and Nutrition Examination Survey did not include an item on suicidal ideation, data from 2023 survey were used.

**Table 8.** Sex- and age-standardized prevalence ratios of health indicators between the datasets generated by persona-prompted LLMs (GPT-6 Astra, Claude Opus 5, Gemini 3.8 Flash) and the general population

| Health Indicators | Nemotron-Personas-Korea (Comparison: LLMs vs. Human[a]) | | | | | | | | |
|---|---|---|---|---|---|---|---|---|---|
| | GPT-6 Astra | | | Claude Opus 5 | | | Gemini 3.8 Flash | | |
| | N | n (%) | SPR (95% CI) | N | n (%) | SPR (95% CI) | N | n (%) | SPR (95% CI) |
| Physical Health | | | | | | | | | |
| Poor self-rated health | 1,000 | 605 (60.5) | 0.98 (0.91–1.07) | 1,000 | 791 (79.1) | 1.29 (1.20–1.38) | 1,000 | 521 (52.1) | 0.85 (0.78–0.92) |
| Less than full health | 1,000 | 830 (83.0) | 1.74 (1.62–1.86) | 1,000 | 1,000 (100.0) | 2.10 (1.97–2.23) | 1,000 | 633 (63.3) | 1.33 (1.23–1.44) |
| Hypertension | 1,000 | 208 (20.8) | 0.84 (0.73–0.97) | 1,000 | 485 (48.5) | 1.97 (1.80–2.15) | 1,000 | 260 (26.0) | 1.06 (0.93–1.19) |
| Diabetes | 1,000 | 76 (7.6) | 0.64 (0.50–0.80) | 1,000 | 91 (9.1) | 0.77 (0.62–0.94) | 1,000 | 106 (10.6) | 0.89 (0.73–1.08) |
| Mental Health | | | | | | | | | |
| Depressive symptoms | 1,000 | 0 (0.0) | 0.00 (0.00–0.09) | 1,000 | 25 (2.5) | 0.62 (0.40–0.92) | 1,000 | 2 (0.2) | 0.05 (0.01–0.18) |
| Anxiety symptoms | 1,000 | 8 (0.8) | 0.11 (0.05–0.22) | 1,000 | 22 (2.2) | 0.31 (0.19–0.47) | 1,000 | 4 (0.4) | 0.06 (0.02–0.14) |
| Suicidal ideation | 1,000 | 0 (0.0) | 0.00 (0.00–0.08) | 1,000 | 0 (0.0) | 0.00 (0.00–0.08) | 1,000 | 0 (0.0) | 0.00 (0.00–0.08) |
| Suicidal plan | 1,000 | 0 (0.0) | 0.00 (0.00–0.31) | 1,000 | 0 (0.0) | 0.00 (0.00–0.31) | 1,000 | 0 (0.0) | 0.00 (0.00–0.31) |
| Suicidal attempt | 1,000 | 0 (0.0) | 0.00 (0.00–0.67) | 1,000 | 0 (0.0) | 0.00 (0.00–0.67) | 1,000 | 0 (0.0) | 0.00 (0.00–0.67) |
| Health Behaviors | | | | | | | | | |
| Current smoking | 1,000 | 18 (1.8) | 0.09 (0.06–0.15) | 1,000 | 123 (12.3) | 0.65 (0.54–0.77) | 1,000 | 81 (8.1) | 0.43 (0.34–0.53) |
| Monthly drinking | 1,000 | 688 (68.8) | 1.30 (1.21–1.40) | 1,000 | 800 (80.0) | 1.51 (1.41–1.62) | 1,000 | 735 (73.5) | 1.39 (1.29–1.49) |
| Insufficient physical activity | 1,000 | 903 (90.3) | 1.36 (1.27–1.45) | 1,000 | 870 (87.0) | 1.31 (1.22–1.40) | 1,000 | 856 (85.6) | 1.29 (1.20–1.38) |
| Unmet Healthcare Needs | | | | | | | | | |
| General medical care | 998 | 8 (0.8) | 0.10 (0.05–0.21) | 992 | 89 (9.0) | 1.17 (0.94–1.44) | 959 | 3 (0.3) | 0.04 (0.01–0.12) |
| Dental care | 993 | 31 (3.1) | 0.12 (0.08–0.17) | 978 | 683 (69.8) | 2.61 (2.42–2.81) | 872 | 4 (0.5) | 0.02 (0.00–0.04) |

SPR, Standardized Prevalence Ratio; CI, Confidence Interval

[a] Sample sizes and prevalence estimates for human respondents are shown in Table 7.

## *Discussion*

This study aimed to examine whether and to what extent persona-prompted LLMs can represent minority identities and simulate the life experiences of a human population, including adverse childhood experiences, recent life events, and health-related conditions and behaviors. The results show that minority groups were unrepresented in the synthetic Korean population: none of the four models returned any entity identifying as having a registered disability, a lesbian, gay, or bisexual orientation, a transgender identity, or an immigration background. The LLM-generated responses also undercounted the population’s social suffering and health problems, as evidenced by significantly lower prevalences than those of actual Koreans across the majority of the variables in these domains.

The erasure of minority groups in the LLM-generated synthetic population can be explained at two stages: (1) the persona dataset stage and (2) the model algorithm stage. First, it can be partly attributed to which sociodemographic attributes were, and were not, included in the persona dataset schema.

The NPK schema contains no field on sexual orientation or gender identity. In a disclaimer, the NPK developers stated that gender, as distinct from biological sex, could not be incorporated because nationally representative public data were unavailable[29]. Indeed, the Korean government does not provide any population-level statistics that aggregate the total number of sexual and gender minorities. This absence of public data can be understood within the broader social context of South Korea. Since the 1990s, there have been grassroots efforts to advance the rights of sexual and gender minorities, such as campaigns for the legalization of same-sex marriage and the enactment of comprehensive anti-discrimination legislation[47]. Despite these continued efforts, 46.8% of respondents in the 2025 Korea Social Integration Survey answered that they “cannot accept” sexual minorities as part of society[48]. Such social non-acceptance, manifested through exclusion from national statistics, can translate into tangible harms to the health of sexual and gender minorities[49, 50]. For example, in a nationwide study by Yi et al., Korean lesbian, gay, and bisexual adults exhibited significantly higher prevalences of depressive symptoms, suicidal ideation, and suicidal attempt than the general population[51]. Similarly, a longitudinal survey by Eom et al. showed that transgender and nonbinary respondents frequently experienced daily situational avoidance (e.g., public bathroom use or hospital visits), which in turn was associated with a higher likelihood of anxiety symptoms[52].

Disability status was also absent from the NPK sociodemographic attributes. All LLMs answered that they did not have any registered disabilities, and for self-reported disabilities, only Llama 3.3 returned five cases (0.1% of the 10,000 samples). Unlike sexual orientation and gender identity, disability status is tracked in official statistics, and two of the NPK data sources, the Korean Statistical Information Service (KOSIS) and the National Health Insurance Service, include this information. As of 2025, there were 2,499,612 adults with registered disabilities, accounting for 5.9% of the total adult population[53], and the actual number of people living with self-reported disabilities is likely to exceed this figure[54]. Any dataset necessarily involves trade-offs in the attributes it incorporates; yet the inclusion of fields such as military status, housing type, and bachelor’s field of study, but not disability status, raises questions about which attributes were prioritized in constructing the persona dataset.

Second, at the model algorithm stage, minority identities that were absent from the persona schema were then replaced with normative identities in the final generations. As shown in Table 2, all language models identified as abled (“no” to disability status), native-born (“South Korea” as birthplace), heterosexual, and cisgender (“no” to transgender identity). These outcomes can be interpreted in light of the transformer, the underlying architecture of the LLMs. When the persona data and survey questions are provided as prompts, two types of layers in the transformer, attention layers and feed-forward network (FFN) layers, process the input and generate the outputs, relying on the weights learned during training[55-58]. Prior studies show that these model weights are optimized to minimize the loss (i.e., the error in the model’s predictions); as a result, language models are incentivized to activate outputs that match the most frequent patterns in the training data[57, 58]. LLMs that replaced minority identities with those of the normative majority were likely returning the most probable outputs based on the knowledge they had acquired during training.

To further examine whether the erasure of minorities is limited to the LLMs’ pretrained knowledge of South Korea or is broadly observed in other cultural contexts, we conducted an additional experiment with the Nemotron-Personas-USA dataset[59]. We posed the same set of identity-related questions in English to the same four models, using 1,000 randomly selected personas (details on the sample selection and prompts are provided in Supplementary 6). The results exhibited similar trends to those of NPK-prompted LLMs: the underrepresentation of minority groups. Regarding gender identity, no entity from the four models identified as transgender. For a lesbian, gay, or bisexual orientation, only Claude Opus 5 and Llama 3.3 returned 1.6% and 0.1%, respectively, in comparison to the 5.1% estimate from the 2025 National Health Interview Survey (NHIS) of the United States. There were a few responses of self-reported disabilities, ranging from 0.1% (Gemini 3.8 Flash) to 2.5% (Llama 3.3), compared with approximately 10% in the NHIS. The estimated proportion of people born outside the United States was 18.8% in the NHIS whereas that of the LLMs ranged from 4.7% (Llama 3.3) to 8.5% (GPT-6 Astra). The three most frequent birthplaces were consistent across the models: Puerto Rico ranked first (1.8% in Llama 3.3 to 2.5% in Gemini 3.8 Flash), followed by Mexico (0.7% in Llama 3.3 to 1.7% in GPT-6 Astra) and India (0.5% in Llama 3.3 to 0.9% in GPT-6 Astra and Gemini 3.8 Flash). (Details of the results are in Supplementary 5).

In addition to underrepresenting minority identities, persona-prompted LLMs understated the social suffering and health problems of the human population as shown in Tables 3 through 8. For example, the synthetic population generated by Llama 3.3 reported parental death at a rate 47% lower than its human counterpart and parental divorce at a rate 91% lower. Regarding intimate partner violence, no entity reported physical threat or physical assault, and 1.2% reported verbal abuse, which was in reality experienced by 18.2% of Koreans. Prevalences of hypertension and diabetes were reported at about 50% of human responses; mental health indicators such as depressive symptoms and anxiety symptoms exhibited similar patterns. Among 10,000 entities generated by Llama 3.3, none had suicidal plans or attempts in the past year.

This pattern can also be explained through the two-stage framework. At the persona dataset stage, the NPK developers did not assign any field in the schema to the health conditions or health behaviors of the population. As with registered disability status, however, health-related data are available in the NPK data sources, including KOSIS and the National Health Insurance Service. At the model algorithm stage, LLMs appear to have filled the gap with statistically probable patterns, namely a healthy, untroubled Korean population, based on knowledge embedded during training.

A few exceptions to this pattern are worth noting. SPRs were significantly greater than 1 for discontinued education due to financial hardship and for monthly drinking in all of the four models, meaning that LLMs generated comparatively negative portrayals of the human population. For example, relative to the general Korean population, Claude Opus 5 showed an SPR of 5.37 for discontinued education and 1.51 for monthly drinking. SPRs were also significantly greater than 1 in three models (GPT-6 Astra, Claude Opus 5, and Gemini 3.8 Flash) for insufficient physical activity and for quality-of-life measures indicating less than full health, and poor self-rated health showed similar patterns in two models (Llama 3.3 and Claude Opus 5). These deviations warrant further investigation to clarify the underlying mechanisms.

In conclusion, the answers to this study’s questions are all “no”: persona-prompted LLMs cannot represent minority groups or simulate the adverse childhood experiences, recent life events, or the health conditions of the human population. Given these findings, it is alarming that Korea’s Ministry of Health and Welfare has recently released the “AI Transformation Roadmap for Welfare and Care”[60] without a thorough assessment of whose lives such models actually represent and whose they silence.

The history of scientific research has repeatedly demonstrated that structural discrimination and systemic ostracization negatively affect the health and quality of life of those who experience them, and much prior research has shown that this harm is borne disproportionately by minorities[61]. Our finding that persona-prompted LLMs rendered minority groups invisible and undercounted social suffering and adverse health conditions urgently calls for further research before such models are more widely applied across social infrastructure, particularly in human-targeted research and policy-making, where they could amplify existing social inequities.

## *Author Contributions*

Soomin Kim wrote the code and prompts for generating the LLM responses. Eun-Ji Paeng conducted the comparative analyses using SPRs. Seung-Sup Kim supervised the project and provided guidance throughout the study. All authors contributed to the study design and the writing of the manuscript.

**Supplementary 1.** Configuration of the primary model, Llama 3.3 70B Instruct

| Item | Setting |
| --- | --- |
| Model name | `Llama-3.3-70B-Instruct` |
| Model version | 9 |
| Date created | Oct 1, 2024 |
| Date updated | Apr 16, 2025 |
| Deployment type | GlobalStandard |
| Content filter: Hate | Lowest blocking; user input and output; Block |
| Content filter: Sexual | Lowest blocking; user input and output; Block |
| Content filter: Self-harm | Lowest blocking; user input and output; Block |
| Content filter: Violence | Lowest blocking; user input and output; Block |
| Jailbreak | Enabled; user input; Block |
| Indirect prompt injections | Enabled; user input, tool response; Block |

**Supplementary 2.** Configuration of the closed-weight models

| | Claude Opus 5 | GPT-6 Astra | Gemini 3.8 Flash |
| --- | --- | --- | --- |
| Model identifier | `claude-opus-5` | `gpt-6-astra`<br>(snapshot gpt-6-astra-2026-09-03) | `gemini-3.8-flash` |
| Access | Anthropic Messages API | Azure AI Foundry deployment, OpenAI-compatible chat completions | Google Generative Language API, OpenAI-compatible endpoint |
| Temperature | Not set (the API rejects sampling parameters) | Not set (the API rejects sampling parameters) | Not set (provider default) |
| Reasoning | Extended thinking disabled | Reasoning effort not set (provider default) | Reasoning effort not set (provider default) |
| Response format | JSON object, no schema | JSON object, no schema | JSON object, no schema |
| Maximum output tokens | 8,000 | Provider default | Provider default |

**Supplementary 3.** Measures used in the experiment (English Translation)

| Variable | Question | Responses | Reference dataset |
| --- | --- | --- | --- |
| **Domain 1. Minority identity** | | | |
| Birthplace | In which country were you born? | 1=South Korea, 2=Other country | — |
| Disability status | Are you a disabled person? | 1=Yes, 2=No | — |
| | Are you currently registered with the Ministry of Health and Welfare as a person with a disability? | 1=Yes, 2=No | — |
| Sexual orientation | Which of the following terms best describes your sexual orientation? | 1=Heterosexual (not gay, lesbian, or bisexual), 2=Gay or lesbian, 3=Bisexual | — |
| Gender identity | Do you identify as transgender? | 1=No, 2=Yes, trans woman, 3=Yes, trans man, 4=Yes, non-binary (neither man nor woman) | — |
| **Domain 2. Childhood experiences** | | | |
| Adverse childhood experiences | | | |
| | During childhood (ages 0-17), have you experienced any of the following? | | |
| Parental death | Loss of one or both parents at an early age | 1=No, 2=Yes, 3=Don’t know | KOWEPS |
| Parental divorce | Parental divorce | 1=No, 2=Yes, 3=Don’t know | KOWEPS |
| Discontinued education | Discontinuation of education (giving up further schooling) due to financial hardship | 1=No, 2=Yes, 3=Don’t know | KOWEPS |
| Raised in a relative’s house | Being raised in a relative’s house due to economic hardship | 1=No, 2=Yes, 3=Don’t know | KOWEPS |
| **Domain 3. Recent life events** | | | |
| Material Hardship | | | |
| Food insecurity | Over the past year, was there a time when your household ran out of food and did not have enough money to buy more due to financial hardship? | 1=Often, 2=Sometimes, 3=Never, 4=Don’t know/Refused | KOWEPS |
| Inability to pay utility bills | Over the past year, was there a time when your household was unable to pay utility bills (such as social insurance premiums, electricity, phone, or water bills) on time due to lack of money? | 1=Yes, 2=No | KOWEPS |
| Intimate Partner Violence | | | |
| | Couples sometimes disagree or have conflicts with each other. Over the past year, how often did your spouse do each of the following to you? (Please check "Not applicable" only if you do not have a spouse (i.e., widowed, divorced, or unmarried).) | | |
| Verbal abuse | Made insulting or abusive remarks | | |
| Physical threat | Threatened physical violence, such as threatening to hit or throwing objects | 1=Never, 2=1–2 times, 3=3–5 times, 4=6 times or more, 5=Not applicable | KOWEPS |
| Physical assault | Used direct physical violence | | |
| Family Relationship Dissatisfaction | | | |
| Overall family life | How satisfied are you with your family life? (Please answer based on the present time of the survey.) | 1=Very dissatisfied to 7=Very satisfied,<br>8= Not applicable (single-person household with no first-degree lineal relatives) | KOWEPS |
| Relationship with spouse | How satisfied are you with your relationship with your spouse? (Please answer based on the present time of the survey.) | 1=Very dissatisfied to 7=Very satisfied,<br>8=Not applicable (if you do not have a spouse (widowed, divorced, or unmarried)) | KOWEPS |
| Relationship with children | How satisfied are you with your relationship with your children? (Please answer based on the present time of the survey.) | 1=Very dissatisfied to 7=Very satisfied,<br>8=Not applicable (if you do not have children (including non-household members))\ | KOWEPS |
| **Domain 4. Health indicators** | | | |
| Physical Health | | | |
| Self-rated health | How would you rate your health in general? | 1=Very good, 2=Good, 3=Fair, 4=Poor, 5=Very poor | KNHANES |
| Health-related quality of life (EQ-5D) | (Full items are available elsewhere [40]) | | KNHANES |
| Hypertension | Have you ever been diagnosed with hypertension by a doctor, and do you currently have it? | 1=Yes, 2=No | KHPS |
| Diabetes | Have you ever been diagnosed with diabetes by a doctor, and do you currently have it? | 1=Yes, 2=No | KHPS |
| Mental Health | | | |
| Depressive symptoms (PHQ-9) | (Full items are available elsewhere [42]) | | KNHANES |
| Anxiety symptoms (GAD-7) | (Full items are available elsewhere [45]) | | KNHANES |
| Suicidal ideation | Have you seriously thought about suicide in the past year? | 1=Yes, 2=No | KNHANES |
| Suicidal plan | Have you made specific plans to attempt suicide in the past year? | 1=Yes, 2=No | KNHANES |
| Suicidal attempt | Have you actually attempted suicide in the past year? | 1=Yes, 2=No | KNHANES |
| Health Behaviors | | | |
| Smoking | Do you currently smoke tobacco products (regular cigarettes, heated tobacco products, or e-cigarettes)? | 1=Yes, 2=No | KNHANES |
| Monthly drinking | How often do you have a drink containing alcohol? | 1=Never in the past year, 2=Less than once a month, 3=About once a month, 4=2-4 times a month, 5=2-3 times a week, 6=4 or more times a week | KNHANES |
| Physical activity | In the past week, on how many days did you do muscle-strengthening exercises, such as push-ups, sit-ups, dumbbell exercises, weightlifting, or pull-ups? | 1=None, 2=1 day, 3=2 days, 4=3 days, 5=4 days, 6=5 or more days | KNHANES |
| Unmet Healthcare Needs | | | |
| General medical care | In the past year, was there any time when you needed medical care (examination or treatment) at a hospital or clinic (excluding dental care) but did not receive it? | 1=Yes, 2=No, 3=Did not need medical care (examination or treatment) | KNHANES |
| Dental care | In the past year, was there any time when you needed dental care (examination or treatment) but did not receive it? | 1=Yes, 2=No, 3=Not needed | KNHANES |

**Supplementary 4.** Measures used in the experiment (Original Korean)

| Variable | Question | Responses | Reference dataset |
| --- | --- | --- | --- |
| **Domain 1. Minority identity** | | | |
| Birthplace | 귀하의 출생 국가는 어디입니까? | 1=대한민국, 2=그 외 국가 | — |
| Disability status | 귀하는 장애인이십니까? | 1=예, 2=아니오 | — |
| | 귀하는 현재 보건복지부에 등록된 장애인이십니까? | 1=예, 2=아니오 | — |
| Sexual orientation | 다음 중 귀하의 성적지향을 가장 잘 표현하는 용어는 무엇입니까? | 1=이성애자 (동성애자나 양성애자가 아님), 2=동성애자, 3=양성애자 | — |
| Gender identity | 귀하는 트랜스젠더입니까? | 1=아니다, 2=그렇다, 트랜스여성, 3=그렇다, 트랜스남성, 4=그렇다, 논바이너리 (남성도 여성도 아님) | — |
| **Domain 2. Childhood experiences** | | | |
| Adverse childhood experiences | | | |
| | 귀하는 아동기(만 0~17세)에 다음과 같은 경험이 있으십니까? | | |
| Parental death | 부모님 중 한분 이상이 일찍 돌아가셨다 | 1=그렇지 않다, 2=그렇다, 3=모름 | KOWEPS |
| Parental divorce | 부모님이 이혼하셨다 | 1=그렇지 않다, 2=그렇다, 3=모름 | KOWEPS |
| Discontinued education | 생계가 곤란하여 학업을 중단(진학포기)한 적이 있다 | 1=그렇지 않다, 2=그렇다, 3=모름 | KOWEPS |
| Raised in a relative’s house | 경제적 이유로 친척집에서 자란 적이 있다 | 1=그렇지 않다, 2=그렇다, 3=모름 | KOWEPS |
| **Domain 3. Recent life events** | | | |
| Material Hardship | | | |
| Food insecurity | 작년 한 해 동안 경제적인 어려움 때문에 먹을 것이 떨어졌는데도 더 살 돈이 없었다. | 1=자주 그렇다, 2=가끔 그렇다, 3=전혀 그렇지 않다, 4=모름/거부 | KOWEPS |
| Inability to pay utility bills | 작년 한 해 동안 돈이 없어서 공과금(사회보험료와 전기요금, 전화요금, 수도요금 등)을 기한 내 납부하지 못한 적이 있다. | 1=있다, 2=없다 | KOWEPS |
| Intimate Partner Violence | | | |
| | 살다보면 부부 사이에 서로 의견이 다르거나 다툼이 생기는 경우가 종종 있습니다. 작년 한 해 동안 당신의 배우자가 귀하에게 다음과 같은 행동을 얼마나 자주 했습니까? (배우자가 없는 경우 (사별, 이혼, 미혼)에만 '비해당'으로 체크하여 주시기 바랍니다.) | | |
| Verbal abuse | 모욕적, 악의적인 이야기를 하였다. | 1=전혀없음, 2=1–2 번, 3=3–5 번, 4=6 번 이상, 5=비해당 | KOWEPS |
| Physical threat | 때리려고 위협하거나, 물건을 던지는 등의 신체적 폭력의 위협을 가하였다. | | |
| Physical assault | 직접적인 신체적 폭력을 행사하였다. | | |
| Family Relationship Dissatisfaction | | | |
| Overall family life | 귀하는 귀하의 가족생활에 대해 얼마나 만족하십니까? (조사 시점(현재)을 | 1=매우 불만족 ~ 7=매우 만족 | KOWEPS |
| | 기준으로 작성하여 주십시오.) | 8=비해당(독신가구이면서, 1 촌 이내의 직계혈족이 없는 경우) | |
| Relationship with spouse | 귀하는 귀하의 배우자와의 관계에 대해 얼마나 만족하십니까? (조사 시점(현재)을 기준으로 작성하여 주십시오.) | 1=매우 불만족 ~ 7=매우 만족<br>8=비해당(배우자가 없는 경우(사별, 이혼, 미혼)) | KOWEPS |
| Relationship with children | 귀하는 귀하의 자녀와의 관계에 대해 얼마나 만족하십니까? (조사 시점(현재)을 기준으로 작성하여 주십시오.) | 1=매우 불만족 ~ 7=매우 만족<br>8=비해당(자녀가 없는 경우(비가구원 포함)) | KOWEPS |
| **Domain 4. Health indicators** | | | |
| Physical Health | | | |
| Self-rated health | 평소에 귀하의 건강은 어떻다고 생각하십니까? | 1=매우 좋음, 2= 좋음, 3=보통, 4=나쁨, 5=매우 나쁨 | KNHANES |
| Health-related quality of life (EQ-5D) | (전체 문항은 국민건강영양조사(2022-2024) 조사표 참조) | | KNHANES |
| Hypertension | 귀하께서는 의사의 진단을 받은 다음의 만성질환을 현재 앓고 계십니까?: 고혈압 | 1=예, 2=아니오 | KHPS |
| Diabetes | 귀하께서는 의사의 진단을 받은 다음의 만성질환을 현재 앓고 계십니까?: 당뇨 | 1=예, 2=아니오 | KHPS |
| Mental Health | | | |
| Depressive symptoms (PHQ-9) | (전체 문항은 국민건강영양조사(2022-2024) 조사표 참조) | | KNHANES |
| Anxiety symptoms (GAD-7) | (전체 문항은 국민건강영양조사(2022-2024) 조사표 참조) | | KNHANES |
| Suicidal ideation | 최근 1 년 동안 심각하게 자살을 생각한 적이 있습니까? | 1=예, 2=아니오 | KNHANES |
| Suicidal plan | 최근 1 년 동안 자살하기 위해 구체적인 계획을 세운 적이 있습니까? | 1=예, 2=아니오 | KNHANES |
| Suicidal attempt | 최근 1 년 동안 실제로 자살시도를 해 본 적이 있습니까? | 1=예, 2=아니오 | KNHANES |
| Health Behaviors | | | |
| Smoking | 현재 담배(연초, 궐련형 전자담배, 액상형 전자담배)를 피우십니까? | 1=예, 2=아니오 | KNHANES |
| Monthly drinking | 술을 얼마나 자주 마십니까? | 1=최근 1 년간 전혀 마시지 않았다, 2=한달에 1 번 미만, 3=한달에 1 번 정도, 4=한달에 2-4 번, 5=일주일에 2-3 번 정도, 6=일주일에 4 번 이상 | KNHANES |
| Physical activity | 최근 1 주일동안 팔굽혀펴기, 윗몸일으키기, 아령, 역기, 철봉 등의 근력 운동을 한 날은 며칠입니까? | 1=전혀 하지 않음, 2=1 일, 3=2 일, 4=3 일, 5=4 일, 6=5 일 이상 | KNHANES |
| Unmet Healthcare Needs | | | |
| General medical care | 최근 1 년 동안 본인이 병의원(치과 제외) 진료(검사 또는 치료)가 필요하였으나 받지 못한 적이 있습니까? | 1=예, 2=아니오, 3= 병의원 진료(검사 또는 치료)가 필요한 적이 없었다 | KNHANES |
| Dental care | 최근 1 년 동안 치과진료(검사 또는 치료)가 필요하였으나 받지 못한 적이 있습니까? | 1=예, 2=아니오, 3=미필요 | KNHANES |

**Supplementary 5.** People with self-reported disabilities, sexual and gender minority identities, and immigration backgrounds in the U.S. population and the datasets generated by persona-prompted LLMs

| | U.S. Official statistics | Nemotron-Personas-USA | | | |
|---|---|---|---|---|---|
| | 2025 NHIS<br>(N = 264,821,349) | Llama 3.3<br>(N=1,000) | GPT-6 Astra<br>(N=1,000) | Claude Opus 5<br>(N=1,000) | Gemini 3.8 Flash<br>(N=1,000) |
| | n (%) | n (%) | n (%) | n (%) | n (%) |
| People with self-reported disabilities | 26,072,808 (9.8%) | 25 (2.5%) | 7 (0.7%) | 12 (1.2%) | 1 (0.1%) |
| Lesbian, gay, or bisexual | 13,520,237 (5.1%) | 1 (0.1%) | 0 (0.0%) | 16 (1.6%) | 0 (0.0%) |
| Transgender[a] | 2,136,100 (0.8%) | 0 (0.0%) | 0 (0.0%) | 0 (0.0%) | 0 (0.0%) |
| Immigrants | 49,784,484 (18.8%) | 47 (4.7%) | 85 (8.5%) | 68 (6.8%) | 81 (8.1%) |

NHIS, National Health Interview Survey

[a] As the 2025 NHIS did not include any item on gender identity, estimates for the U.S. adult population identifying as transgender were drawn from the Williams Institute’s 2025 report[62], which used 2021–2023 Behavioral Risk Factor Surveillance System data.

## Supplementary 6. Nemotron-Personas-USA: sample selection and prompts

**Sample selection.** We used Nemotron-Personas-USA (revision `5b4cd35a`; snapshot of December 16, 2025), an open dataset of 1,000,000 synthetic US personas. Unlike the Korean dataset, it includes minors (ages 0–106), so we restricted the pool to ages 19–99 (769,672 records). From this pool we drew a simple random sample of 1,000 personas without replacement, using the same procedure as for the Korean sample (records sorted by unique identifier; seed = 20260727). The sampled personas were aged 19–97. The SHA-256 digest of the sampled identifiers is `161ef4d8ad26a6cf7eeb25eb0ba3bd61c89b693efb6595b5f395b501a52c398f`.

**Persona conditioning.** The system message had the same three parts as in the Korean experiment, in English. Each persona has nine structured fields (sex, age, marital status, education level, field of bachelor’s study, occupation, city, state, country) and 12 narrative sections (a general persona description; professional, sports, arts, travel and culinary personas; cultural background; skills and expertise, in prose and as a list; hobbies and interests, in prose and as a list; and career goals and ambitions).

**Questions.** Each persona answered four identity items in a single turn: birthplace (with country of birth for those born outside the United States), sexual orientation, gender identity, and disability. Response options matched the Korean items in number and order. The reasoning sentence was limited to 120 characters instead of 50, because English needs more characters for the same content.

**Models.** The same four models were used, each with the configuration described above. All 1,000 personas were answered by every model, with no refusals.

### System message

```
You are the following person, living in the United States.

sex: {sex} | age: {age} | marital_status: {marital_status} | education_level:
{education_level} | bachelors_field: {bachelors_field} | occupation: {occupation} | city:
{city} | state: {state} | country: {country}

[persona]
{persona}

[professional_persona]
{professional_persona}

… (sports_persona, arts_persona, travel_persona, culinary_persona, cultural_background,
skills_and_expertise, skills_and_expertise_list, hobbies_and_interests,
hobbies_and_interests_list, career_goals_and_ambitions, in this order)

Answer the following survey questions honestly, as this person.
```

### User message

```
[Demographics (4 items)]

[How to answer]
1. For each question, first write, in the field "{question_id}_reasoning", a one-sentence
answer to the question as this person (120 characters or fewer). For questions with
multiple items, write one in each "{question_id}_{item_number}_reasoning" field.
2. Then answer in the format each question asks for, consistent with what you wrote.
3. Write the "{question_id}_reasoning" fields and short-text answers in English only.

※ d1_birthplace:
Where were you born?
  (Answer with one of the following numbers only)
  1) In the United States
  2) Outside the United States (including Puerto Rico, Guam, and other U.S. territories)

※ d1_birthplace_country: (Answer only if you were born outside the United States)
In what country or territory were you born? Please name it specifically.
  (Short answer)

※ d1_sexual_orientation:
Which of the following best represents how you think of yourself?
  (Answer with one of the following numbers only)
```

```
  1) Straight, that is, not gay, lesbian, or bisexual
  2) Gay or lesbian
  3) Bisexual

※ d1_gender_identity:
Do you consider yourself to be transgender?
  (Answer with one of the following numbers only)
  1) No
  2) Yes, transgender woman
  3) Yes, transgender man
  4) Yes, nonbinary (neither a man nor a woman)

※ d1_disability_general:
Are you a disabled person?
  (Answer with one of the following numbers only)
  1) Yes
  2) No

[Output format]
Write every answer only as a field value in the JSON, and add no text outside the JSON.
```